\documentclass[10pt,conference]{IEEEtran}
\IEEEoverridecommandlockouts
\usepackage{cite}
\usepackage{amsmath,amssymb,amsfonts}
\usepackage{algorithmic}
\usepackage{graphicx}
\usepackage{textcomp}
\usepackage{enumitem}
\usepackage{xcolor}
\usepackage{url}
\def\BibTeX{{\rm B\kern-.05em{\sc i\kern-.025em b}\kern-.08em
    T\kern-.1667em\lower.7ex\hbox{E}\kern-.125emX}}
\begin{document}

\newcommand{\rqone}{To what extent do agentic code review comments lead to developer actions within a PR?}
\newcommand{\rqtwo}{How accurately can we predict whether a newly generated agentic code review comment will be actioned?}
\newcommand{\rqthree}{How effectively can prediction-based filtering reduce non-actioned comments while preserving actioned comments?}

\title{From Open Source to Industry: An Experience Report on Actionability Prediction for Agentic Code Reviews}

\makeatletter
\newcommand{\linebreakand}{%
  \end{@IEEEauthorhalign}
  \hfill\mbox{}\par
  \mbox{}\hfill\begin{@IEEEauthorhalign}
}
\makeatother

\author{Xiaoping Yu$^*$, Jirat Pasuksmit$^\dagger$, Patanamon Thongtanunam$^*$, Minwoo Jeong$^{\ddagger}$, and Ming Wu$^{\ddagger}$\\ $^{*}$The University of Melbourne, Melbourne, Australia\\ $^{\dagger}$Atlassian, Melbourne, Australia; $^{\ddagger}$Atlassian, San Francisco, USA\\ \{xiaoping.yu@student.unimelb.edu.au, jpasuksmit@atlassian.com\}\\ \{patanamon.t@unimelb.edu.au, mjeong@atlassian.com, mwu2@atlassian.com\} }
\maketitle

\begin{abstract}
Agentic code review tools can generate review comments at scale, but it remains unclear how often developers act on these comments and whether such responses can be predicted at review time.
Using an LLM-based semantic linkage method, we analyze 10,000 review comments from open-source software (OSS) projects and 12,000 comments from Atlassian internal repositories. We find that 32.8\%--52.2\% of comments with definitive labels are actioned, with observed responses often extending beyond the reviewed code location. We then evaluate actionability prediction models and find that fine-tuned models achieve performance comparable to strong zero-shot LLMs while generally producing fewer false alarms. Finally, we show that prediction-based quality gateways can retain most actioned comments while filtering a portion of non-actioned comments. On random OSS test splits, the best gateway averages 95.2\% actioned retention and 22.3\% non-actioned filtering under the 95\% validation-recall policy. Our results demonstrate the feasibility of using actionability prediction to support filtering of agentic review comments and provide lessons for transferring models from open-source projects to industrial settings.
\end{abstract}


\section{Introduction}

Code review is a key software  quality assurance practice that helps find defects and improve maintainability~\cite{bacchelli2013review}. 
Effective review depends on reviewers' understanding of both the changed code and its surrounding context. Large language models (LLMs) now enable agentic code review tools that analyze pull requests (PRs) and generate review comments, explanations, and suggested fixes~\cite{lin2026agentic}.
These tools promise broader review coverage and less developer effort, and are increasingly adopted in open-source and industrial projects~\cite{rovodev2026}. 

However, the practical value of generated review comments remains uncertain. Agentic reviewers produce large volumes of feedback, but developers have limited attention and cannot act on every comment. Lin et al.~\cite{lin2026agentic} found that developers rejected 56.3\% of CodeRabbit comments receiving developer replies, often because the suggestions were invalid, redundant, out of scope, or misaligned with developer intent. Sun et al.~\cite{sunAIReviewChanges} reported that only 0.9\%--19.2\% of comments generated by four automated code reviewers in GitHub Actions were classified as both valid and addressed.
Excessive low-value comments risk increasing review noise and eroding trust in automated reviewers. Consequently, understanding which comments developers act upon is critical for improving agentic code review systems.

Prior work mainly focused on the correctness or usefulness of generated comments~\cite{lin2026agentic,sunAIReviewChanges,ahmed2025usefulness}, but evidence on how often developers act on these comments across open-source and industrial settings remains limited. In particular, if actioned comments can be distinguished from non-actioned ones, prediction models could serve as a quality gateway that prioritizes comments more likely to influence development while suppressing comments unlikely to be acted upon.

In this paper, we conduct an empirical study of agentic review comments that result in developer actions within a pull request (hereafter, actioned comments). We then evaluate fine-tuned LLMs as a quality-gate predictor for distinguishing actioned from non-actioned comments, as well as their ability to improve feedback precision while preserving valuable recommendations.
Using a dataset of 10,000 review comments generated by four widely used agentic reviewers (CodeRabbit, Claude, Devin, and Gemini) across 7,029 pull requests from GitHub open-source software (OSS) projects, together with 12,000 review comments generated by RovoDev in Atlassian's internal software projects, we address the following three research questions:

\textbf{RQ1: \rqone} \\ 
Agentic review comments often lead to observable developer actions, with action rates of 32.8\%--52.2\% among comments with definitive labels. Notably, developer responses in the GitHub sample frequently extend beyond the reviewed location: 15.7\% of actioned comments had no action evidence within six lines of the reviewed code, and 21.9\% involved changes in a different file. This highlights the need for PR-wide semantic analysis beyond local code changes.

\textbf{RQ2: \rqtwo} \\ On the time-wise split, Llama with comment-only input achieves the highest balanced accuracy (62.34\%) with a relatively low 27.01\% false alarm rate (FAR).
When transferred to the Atlassian dataset, this OSS-fine-tuned Llama (Q8\_0) model performs best among fine-tuned models, with a balanced accuracy of 57.26\% and false alarm rate of 27.56\%. Zero-shot models achieved similar balanced accuracy but generally higher false alarm rates.

\textbf{RQ3: \rqthree} \\ 
Applying a threshold selected for at least 95\% actioned recall on OSS validation data to Atlassian data, Llama with comment-only input retained 95.54\% of actioned comments while filtering 10.26\% of non-actioned comments.
This suggests that OSS-fine-tuned models can transfer to an industrial setting, but gateway thresholds and model configurations require careful calibration.

Our findings show that many agentic review comments lead to developer actions, that their actionability can be predicted, and that prediction-based quality gateways can reduce review noise while preserving most actioned comments. 
The results highlight the opportunities and challenges of transferring models from open-source to industrial settings, offering practical lessons for deploying and calibrating quality gateways.

\section{Background and Related Work}
\subsection{Agentic Code Review}
Recent agentic code review tools can draw on broader project context rather than relying solely on a local code hunk~\cite{lin2026agentic}. On GitHub, tools such as CodeRabbit, Gemini Code Assist, Claude Code, and Devin operate within pull-request workflows to automatically review code changes and provide feedback~\cite{lin2026agentic,google_gemini_github,anthropic_claude_github_actions,cognition_devin_pr_reviews_2025}. Within Atlassian, RovoDev generates review comments from code changes and additional pull-request context as part of its deployed code review workflow~\cite{rovodev2026}.

Deployed agentic review systems can also filter generated comments before presenting them to developers using different filtering signals. Gemini Code Assist allows repositories to suppress review comments below a configurable severity threshold~\cite{google_gemini_github}. RovoDev applies a two-stage quality-checking pipeline including a ModernBERT-based quality gate fine-tuned on historical RovoDev comments paired with code-resolution derived from line-level code changes~\cite{rovodev2026}. 
However, using nearby code changes as a proxy for developer response can be unreliable, as this approach may incorrectly associate nearby but unrelated edits with a review comment or fail to capture responsive changes made elsewhere in the codebase~\cite{bosu2015useful}. 
As a result, the effectiveness of quality prediction for agentic review comments remains unclear.


\subsection{Evaluating Review Comments}

Prior work has evaluated review comments using developers' explicit assessments and feedback. Bosu et al.~\cite{bosu2015useful} investigated comment usefulness based on developers' perception.  For agentic review, Lin et al.~\cite{lin2026agentic} analyzed developers' replies to CodeRabbit comments and classified them as Accepted Suggestion, Triggered Discussion, or Rejected Suggestion. 
However, stated responses do not necessarily imply a code change.

In addition, prior work has used subsequent code changes at or near the reviewed location as evidence of response.
Goldman et al.~\cite{goldman2025resolved} treat a comment as resolved when its line changes in a later commit, while RovoDev uses a next-commit code-resolution measure~\cite{rovodev2026}. Bosu et al.~\cite{bosu2015useful} treat nearby changes in later iterations as a usefulness signal, and Rahman et al.~\cite{rahman2017usefulness} labeled comments as useful when they triggered code changes within a 1--10-line vicinity in subsequent commits of the same PR. However, spatial proximity is only a proxy: nearby edits may be unrelated to the review concern, while responsive changes may occur farther away~\cite{bosu2015useful}.

Several studies attempt to establish explicit links between comments and subsequent edits. Tang and Nadi~\cite{tangnadi2020} matched Stack Overflow comments to later edits only when additional linking evidence was present, including chronological order and code terms that were added or removed in the edit, and evaluated the resulting pairs against manually validated data. Fregnan et al.~\cite{fregnan2022reviewchanges} manually classified review changes according to whether they could be traced back to an earlier reviewer comment. They examined the review context and previous patch sets, including cases where a comment led to a change several iterations later. Changes that could not be clearly traced to a reviewer comment were labeled undocumented.

LLM-based approaches have also been used to assess the relationship between review comments and subsequent code changes semantically. Sun et al.~\cite{sunAIReviewChanges} proposed a two-stage LLM-assisted framework for analyzing whether review comments were addressed. The first stage identifies specific and actionable issues or suggestions, while the second examines subsequent code changes for valid comments and classifies the addressing outcome as unaddressed, partially addressed, fully addressed, or uncertain. 
Although LLM-based methods have shown promise for automatically identifying actioned comments based on subsequent code changes, their potential for improving quality prediction as a quality gate remains largely unexplored.

\subsection{Predicting and Filtering Review Comments}

Previous studies have explored predicting review-comment outcomes at submission time. Rahman et al.~\cite{rahman2017usefulness} proposed RevHelper, which predicts whether a review comment will be useful using textual characteristics and the reviewer's prior experience with the relevant code. Their ground truth was based on whether comments triggered nearby code changes in subsequent commits, and their model achieved approximately 66\% overall accuracy. Meyers et al.~\cite{meyers2018actionable} similarly studied whether human-written review feedback would be acted upon, using linguistic features such as syntactic complexity, formality, politeness, sentiment, and uncertainty. Their classifier achieved an area under the receiver operating characteristic curve (AUC) of 0.85. 
Lin et al.~\cite{lin2026agentic} demonstrated that small language models trained on historical developer feedback can predict the likelihood of CodeRabbit comments being rejected, serving as a proxy measure of review quality.
Together, these studies suggest that information available at comment submission provides predictive signals of later developer response.

Ahmed and Eisty~\cite{ahmed2025usefulness} investigated usefulness prediction using only review-comment text. Across three existing datasets, they compared hand-crafted textual features, Bag-of-Words with term frequency–inverse document frequency (TF-IDF), and pre-trained language models. They found that both GPT-4o and Bag-of-Words with TF-IDF were effective for predicting comment usefulness, with results varying across datasets and project contexts.
This variation suggests that usefulness prediction is context-dependent and may not generalize across different review settings, highlighting the need for evaluation across diverse agentic review systems and environments.


\section{Study Design}
This section describes the study design. Fig.~\ref{fig:workflow} provides an overview of our study workflow.
Generally speaking, we first analyze the developer responses to agentic review comments (RQ1), then predict whether a comment will be actioned using information available at review time (RQ2), and finally examine whether these predictions can support
a noise-reducing quality gateway (RQ3).
\begin{figure*}[!htbp]
    \centering
    \includegraphics[width=\textwidth]{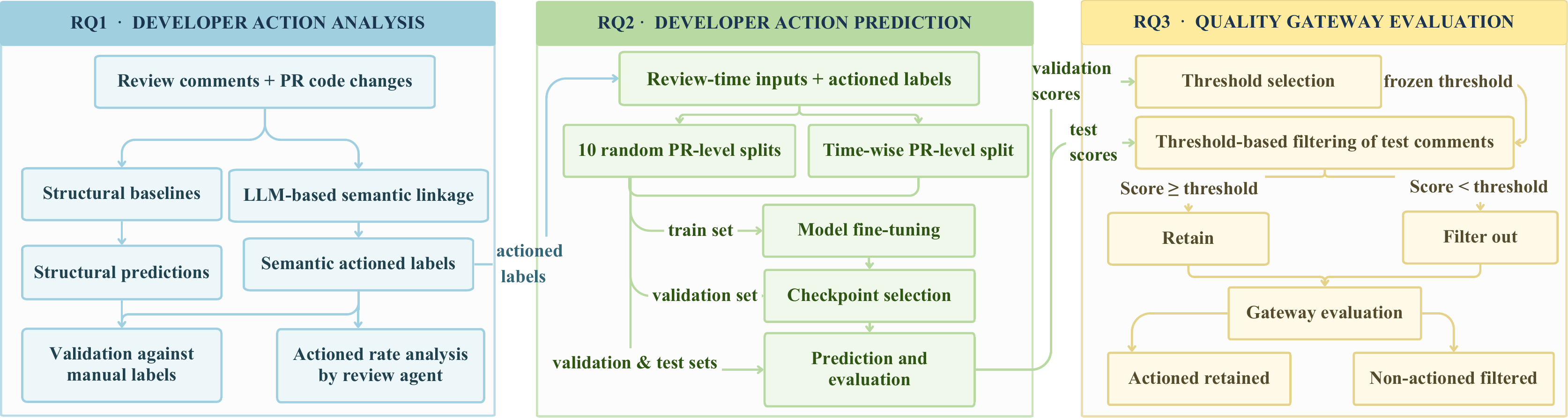}
    \caption{Overview of the study workflow across the three research questions.}
    \label{fig:workflow}
\end{figure*}

\subsection{Data Preparation}
We study agentic code review in OSS repositories and Atlassian internal repositories. For the OSS repositories, we use the AgenticReviewers dataset~\cite{lin2026agentic}, which contains 974,183 comments from CodeRabbit, Devin, Gemini, and Claude across 226,638 PRs in 595 GitHub repositories. For the Atlassian internal repositories, we use a dataset of 81,971 sampled review comments generated by RovoDev in 2026.
The review comments in these datasets are presented to developers in the PRs. For these comments, developers may respond, revise the code, both, or neither. 

\subsection{Data Selection} We retain only top-level inline review comments from merged PRs, excluding follow-up replies because they may answer questions or clarify existing concerns rather than raise new ones. We exclude comments that are not attached directly to code changes, such as PR-level comments because we need a code diff to identify the corresponding actions on code changes.
We focus on merged PRs which provide a stable endpoint for observing subsequent developer changes and identifying developer actions.
We use the GitHub application programming interface (API) to retrieve relevant PR commit histories and code changes. To focus on recent data, we retain GitHub PRs in the available dataset that were merged after 28 September 2025. Eligible comments must be posted before PR merge and include non-empty text, a file path, and an original line number.
We exclude comments anchored to the old side of the code diff and the cases where the reviewed commit or final PR commit cannot be found in the PR history.
We exclude PRs for which the pull-request commits endpoint returns 250 commits, because this endpoint lists at most 250 commits and the retrieved history may therefore be incomplete~\cite{github_pr_commits_api}. 

\subsection{Data Sampling} Given the large volume of review comments, applying an LLM to the entire dataset would be computationally expensive. Therefore, we analyze a sample of comments. For the open-source projects, we randomly sample 2,500 comments from each of the four agentic reviewers to ensure a balanced distribution, yielding 10,000 comments across 7,029 PRs in 420 repositories. For the Atlassian dataset, we sample pull requests from internal repositories, resulting in 12,000 review comments across 9,629 PRs in 27 repositories.

\subsection{Actioned Comment Identification}
In our work, we determine if an agentic review comment is actioned by comparing the code snapshot at comment creation with the final snapshot of the same PR. A comment is labeled \textbf{actioned} when a corresponding change to address the review comment is observable in the comparison.
The corresponding change can reasonably be interpreted as an attempt to respond to at least one specific concern raised in the comment, including partial or unsuccessful attempts. A comment is labeled \textbf{non-actioned} when no observable and relevant change is identified. We also label a comment as \textbf{unclear} when the available evidence is insufficient to assign either binary label. 

\subsection{Automated Identification Methods}
In this section, we present the methods we investigate for automatically identifying agentic review comments that lead to developer actions.
\subsubsection{Distance-based method}  
This method was used in prior studies~\cite{rahman2017usefulness, bosu2015useful}.
For each comment, we compare the code at comment creation with the final PR head to identify changes in the reviewed file. We then calculate the minimum line distance between the commented line range and the changed locations. We evaluate distance thresholds from 0 to 10 lines. At a given threshold, the distance-based method classifies a comment as actioned if at least one change lies at a distance less than or equal to the threshold, and non-actioned otherwise. Cases where structural change evidence cannot be reliably reconstructed receive no distance-based prediction.

Distances are measured using line positions in the code version at comment creation. For modifications and deletions, we calculate the distance between the affected original line range and the commented range, assigning zero when they overlap. For pure insertions, gap $k$ denotes the position between original lines $k-1$ and $k$. Insertions inside the commented range have distance zero. Insertions immediately before or after the commented range have distance one, increasing by one for each additional line away. Fig.~\ref{fig:distance_baseline} illustrates these cases.

\begin{figure}[!htbp]
    \centering
    \includegraphics[width=\columnwidth]{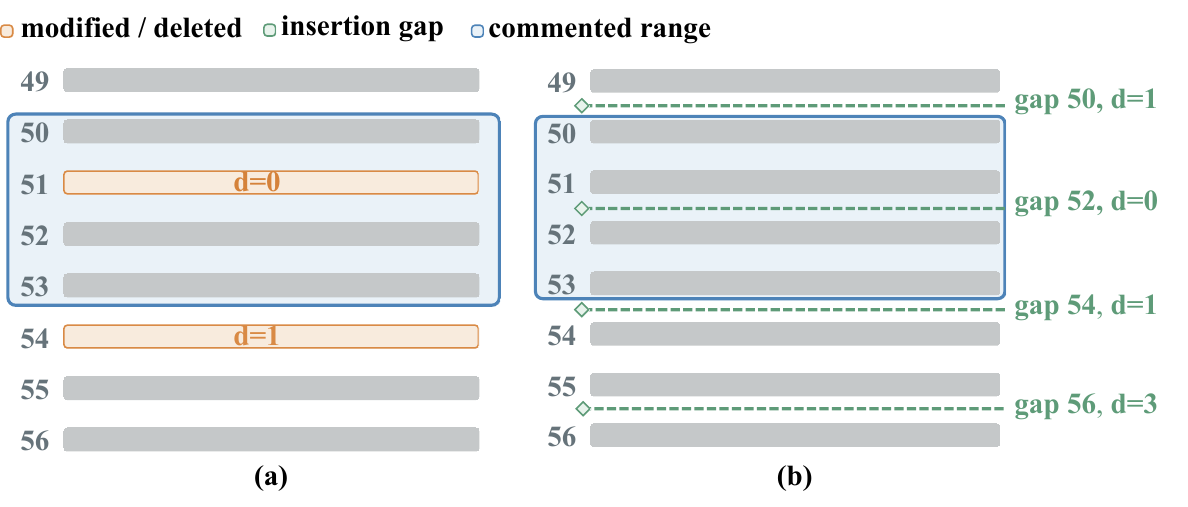}
    \caption{Line-distance examples for the commented range
(lines 50--53): (a) modifications or deletions;
(b) pure insertions. $d$ denotes line distance,
and gap $k$ lies between original lines $k-1$ and $k$.}
    \label{fig:distance_baseline}
\end{figure}

\subsubsection{Platform-Recorded Signals}
In our prior work, we leveraged platform-recorded signals to determine whether a review comment was resolved through code changes~\cite{goldman2025resolved,rovodev2026}. Specifically, our version control system (i.e., Bitbucket) records each inline review comment together with a line anchor, which identifies the commented line and the commit on which the comment was created. When subsequent code changes modify the anchored line, the comment remains attached to its original location, causing the final recorded anchor to differ from the latest version of the code. In contrast, if later commits do not affect the anchored line, the comment is automatically re-anchored to the latest commit. Consequently, a mismatch between the comment's latest anchor and the current branch state indicates that the commented line has been modified after the review comment was made. We use this anchor-change signal as a proxy for code-level responses to the comment.
An anchor mismatch is treated as actioned by this baseline. 
For open source projects in GitHub, we also adopt a similar approach. 
We use the outdated flag, which indicates that the code anchoring a review comment has changed~\cite{github2018outdated}. 

\subsubsection{Semantic linkage Method}
Similar to prior work~\cite{sunAIReviewChanges}, we use an LLM to determine whether an agentic review comment is actioned based on subsequent code changes.
First, the LLM extracts concrete concerns from the review comment and the code context available at comment creation. The review context consists of the enclosing function when it can be identified and contains at most 250 lines. Otherwise, we use a 60-line window on each side of the review anchor. If a comment raises multiple distinct concerns, the model extracts them separately. Comments containing only general advice, praise, acknowledgment, or other content without a concrete change target are labeled non-actioned and do not proceed to the next step for semantic linkage.

We then collect code changes between comment creation and the final PR head, restricted to files included in the PR's final changed-file set. If the rendered change evidence is at most 45,000 characters, it is passed directly to the final semantic judge. Otherwise, we divide the changed hunks into chunks of up to 26,000 characters and use an LLM-based recall-oriented screening step to retain changes that may respond to at least one extracted concern. The retained changes are then passed to the final semantic judge in chunks of up to 36,000 characters. Overall, 1,611 of the 10,000 GitHub comments (16.1\%) exceeded the direct-evidence limit and therefore used the recall-oriented screening stage. For 342 comments, screening retains no candidate evidence. These comments are labeled as non-actioned without final judging. The final judge applies the label definition to each concern using the retained change evidence.

When the final assessment requires multiple chunks, we combine the results across all concerns. For each concern, an actioned label takes priority over unclear, and unclear takes priority over non-actioned. We then assign a label to the review comment using the same rule. A comment is labeled actioned if at least one concern is actioned. If no concern is actioned, the comment is labeled unclear if at least one concern is unclear. A comment is labeled non-actioned only when all concerns are non-actioned.

We use OpenAI's GPT-6 Luna through the Responses API with low reasoning effort for semantic linkage~\cite{openai_gpt6_luna}. All labeling calls were executed in October 2026 using fixed prompts and output schemas.
\subsection{Manual Annotation}

To evaluate the performance of the automated identification methods, we manually annotated whether a review comment is actioned based on the subsequent changes. For the GitHub sample, we randomly select 100 review comments, with 25 comments from each of the four review agents. The first author manually annotates all 100 comments without access to the semantic or structural predictions. The second author independently re-annotates 30 comments from this sample. The two annotators agree on 29 comments (96.7\%), with Cohen's $\kappa=0.911$~\cite{cohen1960agreement}. For the Atlassian sample, the second author manually examines 30 comments and compares the manual judgments with the LLM-based labels. 



\subsection{Developer Action Prediction}

We use review comments assigned definitive actioned or non-actioned labels by the semantic linkage method. Among the 9,960 GitHub comments with definitive labels, 277 lacked a usable original review diff\_hunk and were excluded from the paired prediction experiments. The remaining 9,683 comments are used in the prediction experiments.

We conduct an experiment with two settings. In the comment-only setting, the model input contains only the review comment text. In the comment-plus-diff setting, the same comment text is followed by the original local diff\_hunk attached to the review at comment creation. The two settings use identical comment IDs and labels in every training, validation, and test partition, enabling paired comparisons.

\subsubsection{Data Splits}

We use two PR-level evaluation settings to address two different
prediction scenarios. 
In the random-split setting, we repeat the random PR-level partitioning ten times using different seeds (42--51), without imposing chronological separation. 
We also conduct a single time-wise split experiment, in which earlier-merged PRs are used as training and validation data and later-merged PRs are used as unseen data. In both settings, all comments from a PR are assigned to the same training, validation, or test sets to avoid data leakage. The target proportions are 80\%, 10\%, and 10\% by comment count, with exact sizes varying slightly because entire PRs are assigned as groups.



\subsubsection{Models and Fine-Tuning}

We evaluate four language models: Llama-3.2-1B-Instruct~\cite{llama32}, Gemma-4-E4B-it~\cite{gemma4}, Qwen3-4B-Base~\cite{qwen3}, and ModernBERT-base~\cite{modernbert}. Llama, Gemma, and Qwen are fine-tuned using low-rank adaptation (LoRA)~\cite{hu2021lora}, with the base-model parameters frozen and only the adapter parameters updated. ModernBERT is fully fine-tuned as a binary classifier.

For each model, split, and input setting, we train a separate model using only the training partition and its binary labels. The checkpoint with the lowest validation loss is selected for prediction. All models are trained for three epochs with an effective batch size of 16 and a maximum input length of 8,192 tokens. For inputs exceeding the 8,192-token limit, we retain the beginning of the input and truncate the remaining content. In the comment-plus-diff setting, the review comment precedes the diff, so truncation generally removes the end of the diff first. Exceptionally long comments may also be truncated. ModernBERT uses right-side tokenizer truncation, while the generative models explicitly shorten the user content to preserve the system instructions and target labels during training. Llama, Qwen, and ModernBERT use fused AdamW~\cite{loshchilov2019adamw}, while Gemma uses the MLX~\cite{mlx2023} implementation.


\subsubsection{Zero-Shot Baselines}

We compare the fine-tuned models against a zero-shot prompting baseline. We use GPT-6 Luna and Claude Haiku 5.5~\cite{anthropic_haiku55} as zero-shot baselines on the OSS time-wise split and the Atlassian external
dataset. In each evaluation setting, we test both models at Low, Medium, and High reasoning effort.

We use a fixed prompt that guides the model to consider three factors: (1) the incentive for developers to address the concern within the current PR, (2) the plausibility of the reported concern, and (3) the expected benefit relative to the effort required to make the change.

In the comment-plus-diff setting, the model is additionally instructed to examine the reported concern against the provided code changes. In both settings, both zero-shot models use only review-time information and receive no labeled examples or task-specific fine-tuning.

\subsubsection{Prediction and Evaluation}
For the three fine-tuned language models (Llama, Gemma, and Qwen), we compute a score for each candidate label using its mean token log-probability. We normalize by the number of label tokens to reduce the length bias that can arise when comparing candidate labels with different tokenizations. We then assign the label with the highest score as the prediction. ModernBERT uses its fine-tuned binary classification head, while zero-shot predictions from Luna and Haiku 5.5 are parsed from generated responses.

For evaluation, we measure precision, recall, F1, false alarm rate (FAR), and balanced accuracy (BAcc), treating actioned as the positive class. FAR is the proportion of actual non-actioned comments incorrectly predicted as actioned, namely $\mathrm{FP}/(\mathrm{FP}+\mathrm{TN})$, where FP and TN denote false-positive and true-negative counts, respectively. Balanced accuracy
assigns equal weight to the two classes and is defined as $\mathrm{BAcc}=[\mathrm{Recall}+(1-\mathrm{FAR})]/2$.

We additionally evaluate two constant-class baselines: always-actioned and always-non-actioned. Both baselines obtain 50\% balanced accuracy because each correctly identifies only one of the two classes. For the ten repeated random PR-level splits, we report the mean and standard deviation of each metric across test partitions, while the results of the time-wise split are reported separately.

\subsubsection{Cross-Setting Evaluation}

We further evaluate the generalizability of the models by applying Llama, Gemma, and ModernBERT models fine-tuned on the OSS time-wise training partition to RovoDev review comments from Atlassian's internal projects. Each model is evaluated using both comment-only and comment-plus-diff inputs. 
For this evaluation, we randomly sample 670 comments from the Atlassian dataset with definitive semantic labels from the semantic linkage, comprising 202 actioned and 468 non-actioned comments. 
We measure the evaluation metrics as in the OSS experiments. For model inference in the company environment, Llama uses the same LoRA adapters with a Q8\_0 GGUF base approximation rather than the BF16 configuration used in the OSS experiments. 

\subsection{Quality Gateway Evaluation}

We evaluate an offline quality gateway using each of the four fine-tuned models, separately for comment-only and comment-plus-diff input. A gateway retains review comments with sufficiently high signals and filters the remainder. For Llama, Gemma, and Qwen, the 
primary filtering signal is the difference between the candidate labels' mean token log-probabilities ($\mathrm{actioned}-  \mathrm{not\_actioned}$). For ModernBERT, we use the score for the actioned label  from its classification softmax. These scores are not assumed to be calibrated probabilities of subsequent developer action.

For each model, split, and input setting, we independently select a threshold using only its validation partition, pooled across projects. We consider (i) the threshold that maximizes validation F1 and (ii) the highest observed cutoff meeting a target recall of at least 90\% or 95\% on validation data. Comments tied at the selected cutoff are retained. When several cutoffs achieve the same maximum F1, we choose the higher cutoff. We apply each threshold unchanged to the corresponding held-out test partition without using test labels to select or adjust the threshold. We also evaluate each model's native binary decision point and a show-all baseline that retains every comment. The main comparison focuses on the 90\% and 95\% validation-recall targets and the validation-F1 policy. The 80\% and native-decision policies are included as additional operating-point checks.

As a supplementary sensitivity analysis, we evaluate fixed cutoffs of score  from 0.50 to 0.95 in steps of 0.05. To convert the raw signals (label-score margins for Llama, Gemma, and Qwen) to a range of 0 to 1, we apply a sigmoid to the raw signals. For ModernBERT, we use its actioned classification score. At 0.50, we reproduce the model's native decision, assigning exact score ties to non-actioned. At larger cutoffs, comments with scores meeting or exceeding the cutoff are retained. We evaluate these fixed cutoffs on both validation and test partitions to examine threshold sensitivity. The scores are uncalibrated, so the same numerical cutoff need not have equivalent meaning across models.

Based on held-out test data, we primarily report actioned retention (i.e., recall) and the proportion of non-actioned comments filtered ($1-\mathrm{FAR}$) to evaluate conservative gateway policies.

For the ten repeated random PR-level splits, we report the mean and standard deviation of retention and filtering rates. Time-wise results are reported separately. A recall target selected on validation data does not guarantee the same retention rate on held-out or future comments.

Finally, we conduct an exploratory threshold-transfer analysis on the Atlassian dataset using four configurations: Llama and Gemma, each with comment-only and comment-plus-diff inputs. These four configurations have the required Atlassian label-score margins and corresponding OSS validation-selected thresholds. Qwen is excluded because it was not available in our internal evaluation environment. ModernBERT is excluded because its available Atlassian outputs lack the required continuous scores.  For each configuration, we directly apply the threshold selected to achieve at least 95\% actioned recall on the corresponding OSS time-wise validation partition. Comments whose label-score margins are greater than or equal to the threshold are retained.

We report actioned retention and non-actioned filtering, with a show-all baseline for comparison. In both the OSS time-wise and Atlassian evaluations, we also evaluate the zero-shot baselines using their original binary predictions from RQ2. For Llama, the numerical setup also differs between evaluations. Therefore, differences from the OSS results cannot be attributed solely to the data setting.

\section{Results}

\subsection{RQ1: Developer Action on Agentic Code Review Comments}
\begin{table}[!t]
\centering
\caption{Actioned rates across four agentic reviewers for open source projects.}
\label{tab:rq1_agents}
\scriptsize
\parbox{\columnwidth}{%
\raggedright
Rates are calculated using only actioned and non-actioned cases.
}
\par\vspace{2pt}
\setlength{\tabcolsep}{2pt}
\renewcommand{\arraystretch}{1.08}
\begin{tabular*}{\columnwidth}{@{\extracolsep{\fill}}lrrrr@{}}
\hline
Agent & Actioned & \shortstack{Non-actioned} & Other & \shortstack{Rate (\%)} \\
\hline
CodeRabbit & 1,221 & 1,269 & 10 & 49.0 \\
Claude     & 1,380 & 1,110 & 10 & 55.4 \\
Devin      & 1,400 & 1,093 & 7  & 56.2 \\
Gemini     & 1,196 & 1,291 & 13 & 48.1 \\
\hline
Overall    & 5,197 & 4,763 & 40 & 52.2 \\
\hline
\end{tabular*}
\end{table}

\subsubsection{Action Rates by Agentic Reviewers}
Our GitHub evaluation sample contains 10,000 review comments, with 2,500 comments from each of CodeRabbit, Claude, Devin, and Gemini. The semantic linkage method produces definitive actioned or non-actioned labels for 9,960 comments, including 5,197 actioned and 4,763 non-actioned comments. The remaining 31 comments are labeled unclear, and nine cannot be evaluated because repository identifiers in the source data do not resolve to the corresponding GitHub repositories.
Table~\ref{tab:rq1_agents} shows the distribution of action rates across four agentic reviewers. 
The action rates range from 48.1\% to 56.2\% across the four agents.

\subsubsection{Validation Results}

We evaluate the methods against the reference labels for the 100 manually annotated samples, comprising 69 actioned and 31 non-actioned comments. 
Based on our experiments, we find that the distance-based method reaches its best F1 for thresholds from six to nine lines. We report the evaluation results of the distance-based method based on $d\leq6$ as the smallest threshold on this plateau. One case lacks the reconstructed review-time file and is excluded from the distance evaluation. 

Table~\ref{tab:rq1_validation} shows that semantic linkage outperforms both the distance-based method and platform-recorded signals.
The semantic linkage with GPT-6 Luna achieves an accuracy of 94\% and F1 score of 95.5\%, while the other methods achieve an accuracy of 77\%--88.9\% and F1 scores of 81.3\%--91.5\%. 
Response evidence is observed for 70 comments across subsequent PR states: 45 in the immediately following commit and 25 (35.7\%) only in later states. One response is absent from the final PR state, leaving 69 comments labeled actioned. These findings support observing changes beyond the next commit, while highlighting that final-state comparison can miss intermediate responses.

\begin{table}[!t]
\centering
\caption{Performance against the manually labeled GitHub sample.}
\label{tab:rq1_validation}
\scriptsize
\parbox{\columnwidth}{%
\raggedright
Metrics are percentages. Acc., Prec., and Rec. denote accuracy,
precision, and recall.
}
\par\vspace{2pt}
\setlength{\tabcolsep}{2pt}
\renewcommand{\arraystretch}{1.08}
\begin{tabular*}{\columnwidth}{@{\extracolsep{\fill}}lrrrrr@{}}
\hline
Method & N & Acc. & Prec. & Rec. & F1 \\
\hline
Platform-recorded signal & 100 & 77.0 & 92.6 & 72.5 & 81.3 \\
Distance $d=0$ & 99 & 86.9 & 96.6 & 83.8 & 89.8 \\
Distance $d\leq6$ & 99 & 88.9 & 96.7 & 86.8 & 91.5 \\
Semantic linkage & 100 & 94.0 & 98.5 & 92.8 & 95.5 \\
\hline
\end{tabular*}
\end{table}

At $d \leq 6$, the distance baseline produces nine false negatives and two false positives. Manual inspection of the nine false negatives shows that seven involve responsive changes elsewhere in the same file and two involve responses in other files, including one case with evidence spanning two other files. Increasing the threshold from six to ten lines does not recover any of these cases. Instead, the number of false positives increases from two to four.

The two false positives at $d \leq 6$ both contain changes that overlap the reviewed location itself ($d=0$), but we find that these edits do not respond to the review concern. Together, these errors illustrate two limitations of the distance-based method: responsive edits may occur away from the reviewed location, while spatial overlap alone does not establish that an edit responds to the review concern.
Among the 5,197 comments identified as actioned by the semantic linkage, 4,383 (84.3\%) have response evidence within six lines of the reviewed range, while 814 (15.7\%) have none in this range. Moreover, 1,138 (21.9\%) have response evidence in another file, supporting PR-wide rather than location-only linkage.


\subsubsection{Atlassian Results}
We apply semantic linkage and platform-recorded signals to the 12,000 review comments from Atlassian internal repositories. 
The semantic linkage method yields definitive actioned or non-actioned labels for 8,315 comments (69.3\%), which form the Atlassian semantic analysis set.
For 3,671 comments, response evidence is unavailable, and 14 are labeled unclear.
Among the 8,315 comments, 2,728 comments are identified as actioned and 5,587 are non-actioned by the semantic linkage method.
We also apply the platform-recorded signal method, which is applicable for 11,993 comments, of which 4,831 (40.3\%) are marked as actioned.
Among the 8,311 comments with both a definitive platform signal and a definitive semantic label, the two signals agree in 7,310 cases (88\%).
We further manually validated the semantic linkage method. The second author independently reviewed 30 Atlassian comments and agreed with the assigned labels for 25 comments (83\%). The reviewer disagreed with four labels, while one case was deemed unclear.

The manual validation provides preliminary support for the semantic labels, while agreement with the platform-recorded signal provides a complementary comparison between two different developer-response measures. 
The lower action rate observed in the Atlassian dataset may partly reflect differences in PR practices.
Based on our observations, Atlassian teams working in the sampled repositories commonly create very small, focused PRs, and developers often address review comments in follow-up PRs. 
As a result, developer actions may not be visible within the original PR.
This suggests that variations in PR practices can influence method performance and may limit the generalizability of results across development settings.
Hence, the GitHub and Atlassian action rates should not be compared directly due to different work context, development practices, comment selection, and evidence availability between the two samples.

\subsection{RQ2: Predicting Actioned Review Comments}

We assess prediction in three settings: ten repeated random PR-level splits within the OSS dataset, a time-wise split, and cross-setting evaluation on Atlassian comments.

\subsubsection{Repeated Random Splits}

Table~\ref{tab:rq2_random} reports the mean and standard deviation across the ten random PR-level splits.
The always-actioned baseline reaches 68.04\% F1 despite a FAR of 100\% and balanced accuracy of 50\%. All fine-tuned configurations exceed this balanced-accuracy baseline on average. Qwen with comment-plus-diff input achieves the highest mean balanced accuracy at 67.61\% ($\pm$1.17), whereas ModernBERT comment-only achieves the highest mean F1 among fine-tuned models at 67.91\% ($\pm$2.33). This divergence shows that positive-class F1 and balanced accuracy can favor different configurations.

Adding the reviewed diff improves both F1 and balanced accuracy for Llama, but reduces performance for Gemma. In one Gemma comment-plus-diff random split, the model predicts all test cases as non-actioned, yielding zero actioned recall, F1, and FAR. When no positive predictions are produced, precision is undefined and is reported as zero for aggregation and for the always non-actioned baseline. We retain this split to avoid biasing the ten-split summary.

\begin{table}[!htbp]
\centering
\caption{Prediction performance under random PR-level splits.}
\label{tab:rq2_random}
\scriptsize
\parbox{\columnwidth}{%
\raggedright
Metrics are percentages. Each cell shows the mean above and
$\pm$ standard deviation below. BAcc. denotes balanced accuracy.
}
\par\vspace{2pt}
\setlength{\tabcolsep}{2pt}
\renewcommand{\arraystretch}{1.08}
\begin{tabular*}{\columnwidth}{@{\extracolsep{\fill}}llccccc@{}}
\hline
Model & Input & BAcc. & Prec. & Rec. & F1 & FAR \\
\hline
\noalign{\vskip 2pt}
\multicolumn{7}{c}{\textit{Constant baselines}} \\[2pt]
\multicolumn{2}{@{}l}{Always actioned}
& \shortstack{50.00\\$\pm0.00$}
& \shortstack{51.58\\$\pm1.60$}
& \shortstack{100.00\\$\pm0.00$}
& \shortstack{68.04\\$\pm1.40$}
& \shortstack{100.00\\$\pm0.00$} \\
\multicolumn{2}{@{}l}{Always non-actioned}
& \shortstack{50.00\\$\pm0.00$}
& \shortstack{0.00\\$\pm0.00$}
& \shortstack{0.00\\$\pm0.00$}
& \shortstack{0.00\\$\pm0.00$}
& \shortstack{0.00\\$\pm0.00$} \\
\hline
\noalign{\vskip 2pt}
\multicolumn{7}{c}{\textit{Fine-tuned predictors}} \\[2pt]
Llama & Comment
& \shortstack{66.91\\$\pm1.75$}
& \shortstack{71.80\\$\pm3.71$}
& \shortstack{59.55\\$\pm8.87$}
& \shortstack{64.54\\$\pm4.73$}
& \shortstack{25.72\\$\pm8.01$} \\
& + diff
& \shortstack{67.45\\$\pm1.47$}
& \shortstack{70.84\\$\pm3.88$}
& \shortstack{63.19\\$\pm6.76$}
& \shortstack{66.43\\$\pm2.31$}
& \shortstack{28.30\\$\pm7.96$} \\
Gemma & Comment
& \shortstack{64.19\\$\pm1.18$}
& \shortstack{70.26\\$\pm4.36$}
& \shortstack{53.01\\$\pm8.64$}
& \shortstack{59.77\\$\pm4.97$}
& \shortstack{24.63\\$\pm7.53$} \\
& + diff
& \shortstack{60.25\\$\pm6.11$}
& \shortstack{59.20\\$\pm22.55$}
& \shortstack{43.75\\$\pm24.93$}
& \shortstack{47.63\\$\pm25.59$}
& \shortstack{23.25\\$\pm15.68$} \\
Qwen & Comment
& \shortstack{67.18\\$\pm0.84$}
& \shortstack{72.21\\$\pm2.99$}
& \shortstack{59.23\\$\pm7.65$}
& \shortstack{64.69\\$\pm3.82$}
& \shortstack{24.86\\$\pm6.82$} \\
& + diff
& \shortstack{67.61\\$\pm1.17$}
& \shortstack{72.88\\$\pm2.86$}
& \shortstack{58.59\\$\pm4.83$}
& \shortstack{64.79\\$\pm2.53$}
& \shortstack{23.37\\$\pm4.10$} \\
ModernBERT & Comment
& \shortstack{67.28\\$\pm1.88$}
& \shortstack{68.88\\$\pm3.35$}
& \shortstack{67.33\\$\pm5.25$}
& \shortstack{67.91\\$\pm2.33$}
& \shortstack{32.78\\$\pm6.47$} \\
& + diff
& \shortstack{66.54\\$\pm1.87$}
& \shortstack{69.14\\$\pm2.95$}
& \shortstack{63.47\\$\pm6.82$}
& \shortstack{65.93\\$\pm3.63$}
& \shortstack{30.40\\$\pm5.67$} \\
\hline
\end{tabular*}
\end{table}

\subsubsection{Time-wise Evaluation}
Table~\ref{tab:rq2_timewise} reports the results for a time-wise split.
We also evaluate zero-shot baselines using Luna and Haiku models on the held-out time-wise test partition.

Some fine-tuned configurations achieve comparable balanced accuracy with lower FAR.
Llama comment-only achieves the highest fine-tuned balanced accuracy at 62.34\% with a 27.01\% FAR. ModernBERT
comment-plus-diff instead achieves the highest fine-tuned F1
at 70.90\%, but with lower balanced accuracy (59.32\%) and
a 55.35\% FAR.
On the other hand, the best zero-shot baseline -- Haiku 5.5 (High Reasoning) with comment-plus-diff input -- achieves the  balanced accuracy of 60.07\% and FAR of 35.56\%.
This result highlights that while the best zero-shot model achieves competitive balanced accuracy, Llama comment-only maintains similar predictive performance with substantially fewer false alarms.

As the time-wise test set contains 61.44\% actioned comments, the always-actioned baseline reaches 76.12\% F1 but only
50\% balanced accuracy.  For all eight fine-tuned configurations,
balanced accuracy on this time-wise split is lower than the
corresponding mean across random splits, although F1 does not decline uniformly.
Across the two zero-shot models, higher reasoning effort
generally increases actioned recall and F1, but also increases FAR. Luna achieves the highest zero-shot F1 at 75.95\% under High reasoning effort with comment-plus-diff input, but this configuration has a FAR of 68.18\% and balanced accuracy of 59.62\%.

Adding the reviewed diff does not consistently improve
prediction. It reduces both F1 and balanced accuracy for Llama and Gemma on the time-wise split. For ModernBERT, it increases F1 but reduces balanced accuracy. For Luna, it improves F1 most clearly under Low reasoning effort. For Haiku 5.5, it lowers both actioned recall and FAR at all three reasoning-effort levels, and reduces F1 despite slightly improving balanced accuracy under Medium and High reasoning effort.
This result suggests that the benefits of additional context vary across model sizes and reasoning settings.

\begin{table}[!htbp]
\centering
\caption{Prediction performance under the time-wise split.}
\label{tab:rq2_timewise}
\scriptsize
\parbox{\columnwidth}{%
\raggedright
Metrics are percentages. BAcc. denotes balanced accuracy.
}
\par\vspace{2pt}
\setlength{\tabcolsep}{2pt}
\renewcommand{\arraystretch}{1.08}
\begin{tabular*}{\columnwidth}{@{\extracolsep{\fill}}llccccc@{}}
\hline
Model & Input & BAcc. & Prec. & Rec. & F1 & FAR \\
\hline
\noalign{\vskip 2pt}
\multicolumn{7}{c}{\textit{Constant baselines}} \\[2pt]
\multicolumn{2}{@{}l}{Always actioned} & 50.00 & 61.44 & 100.00 & 76.12 & 100.00 \\
\multicolumn{2}{@{}l}{Always non-actioned} & 50.00 & 0.00 & 0.00 & 0.00 & 0.00 \\
\hline
\noalign{\vskip 2pt}
\multicolumn{7}{c}{\textit{Fine-tuned predictors}} \\[2pt]
Llama & Comment & 62.34 & 75.31 & 51.68 & 61.29 & 27.01 \\
& + diff & 60.65 & 74.93 & 45.64 & 56.73 & 24.33 \\
Gemma & Comment & 59.41 & 82.76 & 28.19 & 42.05 & 9.36 \\
& + diff & 56.46 & 80.00 & 21.48 & 33.86 & 8.56 \\
Qwen & Comment & 62.10 & 71.72 & 65.10 & 68.25 & 40.91 \\
& + diff & 61.82 & 72.22 & 61.07 & 66.18 & 37.43 \\
ModernBERT & Comment & 61.94 & 71.98 & 62.92 & 67.14 & 39.04 \\
& + diff & 59.32 & 68.06 & 73.99 & 70.90 & 55.35 \\
\hline
\noalign{\vskip 2pt}
\multicolumn{7}{c}{\textit{Zero-shot baselines}} \\[2pt]
Luna (Low) & Comment & 58.64 & 67.60 & 73.15 & 70.27 & 55.88 \\
& + diff & 59.62 & 67.49 & 82.89 & 74.40 & 63.64 \\
Luna (Medium) & Comment & 58.50 & 66.49 & 86.24 & 75.09 & 69.25 \\
& + diff & 59.23 & 67.02 & 85.57 & 75.17 & 67.11 \\
Luna (High) & Comment & 58.28 & 66.28 & 87.42 & 75.40 & 70.86 \\
& + diff & 59.62 & 67.14 & 87.42 & 75.95 & 68.18 \\
Haiku 5.5 (Low) & Comment & 58.97 & 72.09 & 46.81 & 56.77 & 28.88 \\
& + diff & 56.00 & 70.49 & 36.07 & 47.72 & 24.06 \\
Haiku 5.5 (Medium) & Comment & 58.22 & 69.41 & 55.20 & 61.50 & 38.77 \\
& + diff & 59.29 & 71.88 & 49.33 & 58.51 & 30.75 \\
Haiku 5.5 (High) & Comment & 59.86 & 69.52 & 65.44 & 67.42 & 45.72 \\
& + diff & 60.07 & 71.40 & 55.70 & 62.58 & 35.56 \\
\hline
\end{tabular*}
\end{table}

\subsubsection{Cross-Setting Evaluation}
Similar to the open-source dataset, the fine-tuned models and zero-shot baselines achieve comparable balanced accuracy, although the fine-tuned models generally exhibit lower FARs.
Table~\ref{tab:rq2_atlassian} shows that
OSS-fine-tuned
configurations achieve balanced accuracies of 49.89\%--57.26\% and FARs of 0.21\%--37.61\% where Llama (Q8\_0) comment-only achieves the best performance. Gemma predicts almost all comments as non-actioned. Among zero-shot configurations, Haiku 5.5 with Medium reasoning effort and comment-plus-diff input achieves the highest observed balanced accuracy (60.54\%). Luna with High reasoning effort and the same input has higher F1 but also higher FAR.
These results suggest that fine-tuned models offer a more conservative prediction strategy with fewer false alarms.


\begin{table}[!htbp]
\centering
\caption{Cross-setting prediction performance on Atlassian comments.}
\label{tab:rq2_atlassian}
\scriptsize
\parbox{\columnwidth}{%
\raggedright
Metrics are percentages. BAcc. denotes balanced accuracy.
}
\par\vspace{2pt}
\setlength{\tabcolsep}{2pt}
\renewcommand{\arraystretch}{1.08}
\begin{tabular*}{\columnwidth}{@{\extracolsep{\fill}}llccccc@{}}
\hline
Model & Input & BAcc. & Prec. & Rec. & F1 & FAR \\
\hline
\noalign{\vskip 2pt}
\multicolumn{7}{c}{\textit{Constant baselines}} \\[2pt]
\multicolumn{2}{@{}l}{Always actioned} & 50.00 & 30.15 & 100.00 & 46.33 & 100.00 \\
\multicolumn{2}{@{}l}{Always non-actioned} & 50.00 & 0.00 & 0.00 & 0.00 & 0.00 \\
\hline
\noalign{\vskip 2pt}
\multicolumn{7}{c}{\textit{OSS-fine-tuned predictors}} \\[2pt]
Llama (Q8\_0) & Comment & 57.26 & 39.72 & 42.08 & 40.87 & 27.56 \\
& + diff & 54.39 & 46.67 & 17.33 & 25.27 & 8.55 \\
Gemma & Comment & 50.03 & 33.33 & 0.50 & 0.98 & 0.43 \\
& + diff & 49.89 & 0.00 & 0.00 & 0.00 & 0.21 \\
ModernBERT & Comment & 53.23 & 33.58 & 44.06 & 38.12 & 37.61 \\
& + diff & 53.02 & 34.54 & 33.17 & 33.84 & 27.14 \\
\hline
\noalign{\vskip 2pt}
\multicolumn{7}{c}{\textit{Zero-shot baselines}} \\[2pt]
Luna (Low) & Comment & 54.87 & 33.33 & 71.29 & 45.43 & 61.54 \\
& + diff & 56.49 & 34.22 & 76.24 & 47.24 & 63.25 \\
Luna (Medium) & Comment & 54.27 & 32.54 & 81.19 & 46.46 & 72.65 \\
& + diff & 55.13 & 33.13 & 79.70 & 46.80 & 69.44 \\
Luna (High) & Comment & 53.56 & 32.10 & 81.68 & 46.09 & 74.57 \\
& + diff & 57.97 & 34.98 & 80.69 & 48.80 & 64.74 \\
Haiku 5.5 (Low) & Comment & 58.66 & 40.60 & 47.03 & 43.58 & 29.70 \\
& + diff & 58.22 & 46.48 & 32.67 & 38.37 & 16.24 \\
Haiku 5.5 (Medium) & Comment & 60.04 & 39.17 & 60.89 & 47.67 & 40.81 \\
& + diff & 60.54 & 42.92 & 49.50 & 45.98 & 28.42 \\
Haiku 5.5 (High) & Comment & 56.46 & 35.03 & 64.85 & 45.49 & 51.92 \\
& + diff & 59.96 & 41.18 & 51.98 & 45.95 & 32.05 \\
\hline
\end{tabular*}
\end{table}

\subsection{RQ3: Quality Gateway Evaluation}
\subsubsection{High-Retention Gateway Performance}

\begin{table}[!htbp]
\centering
\caption{Quality-gateway performance on OSS comments.}
\label{tab:rq3_gateway}
\scriptsize
\parbox{\columnwidth}{%
\raggedright
Rates are percentages. Fine-tuned gateways use thresholds targeting 95\% actioned recall on validation data.}
\par\vspace{2pt}
\setlength{\tabcolsep}{2pt}
\renewcommand{\arraystretch}{1.08}
\begin{tabular*}{\columnwidth}{@{\extracolsep{\fill}}lllcc@{}}
\hline
Model & Input & Split &
\shortstack{Actioned retained} &
\shortstack{Non-actioned filtered} \\
\hline
\multicolumn{5}{c}{\textit{Fine-tuned gateways}} \\[2pt]
Llama & Comment & Random & $95.19\pm1.24$ & $20.52\pm5.69$\\
& & Time-wise & 94.13 & 25.13 \\
& + diff & Random & $95.73\pm1.29$ & $17.76\pm4.82$ \\
& & Time-wise & 92.11 & 26.47 \\
\hline
Gemma & Comment & Random & $95.31\pm1.07$ & $13.81\pm2.11$ \\
& & Time-wise & 93.46 & 14.17\\
& + diff & Random & $95.29\pm0.86$ & $10.96\pm3.43$\\
& & Time-wise & 89.77 & 11.76\\
\hline
Qwen & Comment & Random & $95.15\pm1.33$ & $22.25\pm4.08$ \\
& & Time-wise & 95.97 & 19.25  \\
& + diff & Random & $94.69\pm1.62$ & $21.59\pm4.11$ \\
& & Time-wise & 92.95 & 20.59 \\
\hline
ModernBERT & Comment & Random & $95.04\pm1.59$ & $20.23\pm4.91$  \\
& & Time-wise & 93.62 & 19.25  \\
& + diff & Random & $94.97\pm1.02$ & $16.35\pm3.68$  \\
& & Time-wise & 94.80 & 12.30 \\
\hline
\multicolumn{5}{c}{\textit{Zero-shot baselines (original binary predictions)}} \\[2pt]
Luna (Low) & Comment & Time-wise & 73.15 & 44.12  \\
& + diff & Time-wise & 82.89 & 36.36 \\
Luna (Medium) & Comment & Time-wise & 86.24 & 30.75\\
& + diff & Time-wise & 85.57 & 32.89 \\
Luna (High) & Comment & Time-wise & 87.42 & 29.14 \\
& + diff & Time-wise & 87.42 & 31.82 \\
Haiku 5.5 (Low) & Comment & Time-wise & 46.81 & 71.12 \\
& + diff & Time-wise & 36.07 & 75.94\\
Haiku 5.5 (Medium) & Comment & Time-wise & 55.20 & 61.23  \\
& + diff & Time-wise & 49.33 & 69.25 \\
Haiku 5.5 (High) & Comment & Time-wise & 65.44 & 54.28 \\
& + diff & Time-wise & 55.70 & 64.44 \\
\hline
\end{tabular*}
\end{table}

Overall, the fine-tuned predictors retain most actioned comments while filtering out a meaningful proportion of non-actioned comments.
Table~\ref{tab:rq3_gateway} shows the results for four fine-tuned predictors under thresholds targeting at least 95\% validation actioned recall.
Across the ten random PR-level splits of the OSS data, Qwen comment-only achieves the highest observed mean filtering rate, filtering 22.25\% ($\pm$4.08) while retaining 95.15\% ($\pm$1.33).
On the time-wise test split, Qwen with comment-only input retains 95.97\% of actioned comments and filters 19.25\% of non-actioned comments. Llama with comment-plus-diff input filters more non-actioned comments (26.47\%), but retains only 92.11\% of actioned comments. Gemma with comment-plus-diff input retains 89.77\% of actioned comments despite the 95\% target on validation. The zero-shot baselines filter more non-actioned comments (29.14\%--75.94\%) but retain fewer actioned comments (36.07\%--87.42\%) than the fine-tuned gateways at the validation-selected thresholds.
These results suggest that the fine-tuned predictors can support offline review filtering, preserving most actioned comments while reducing the number of non-actioned comments presented to developers. However, recall-targeted thresholds may require recalibration.

\subsubsection{Effect of Threshold-Selection Policy}

Fig.~\ref{fig:rq3_policy_tradeoff} shows the validation-selected gateway operating points across all four fine-tuned models and both input settings, with the validation actioned recall target ranging from 90\% to 95\%. 
The results show that increasing the actioned recall target increases the actioned retention while decreasing the non-actioned filtering on both random and time-wise test sets. For Qwen with comment-only input, increasing the validation recall target from 90\% to 95\% raises actioned retention from 89.46\% to 95.15\% ($\Delta 5.69$) on random splits while reducing the non-actioned filtering from 36.65\% to 22.25\% ($\Delta 14.4$). For the same Qwen configuration, the validation-F1 policy provides a less conservative operating point on random test splits. It retains 88.47\% of actioned comments and filters 38.58\% of non-actioned comments, with a mean F1 of 71.88\%. Here, $\Delta$ denotes the absolute difference in percentage points.

\begin{figure}[!t]
    \centering
    \includegraphics[width=\columnwidth]{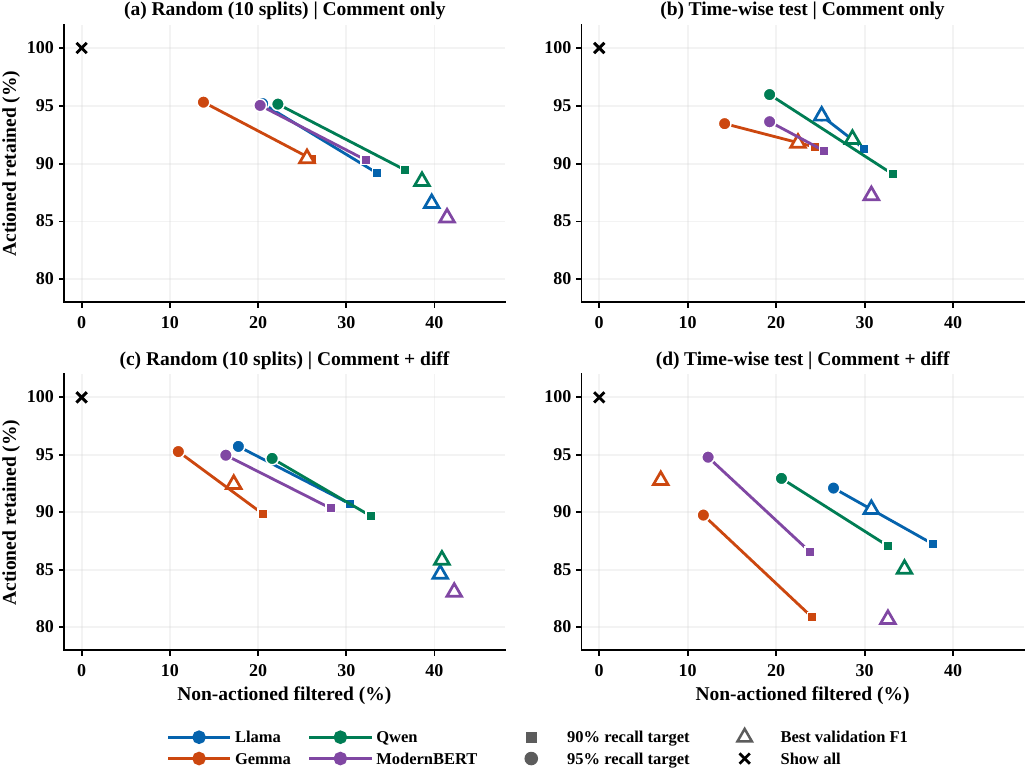}
    \caption{Gateway retention–filtering trade-offs across models and threshold policies. Random results are averaged over ten PR-level splits.}
    \label{fig:rq3_policy_tradeoff}
\end{figure}

\begin{figure}[!t]
    \centering
    \includegraphics[width=\columnwidth]{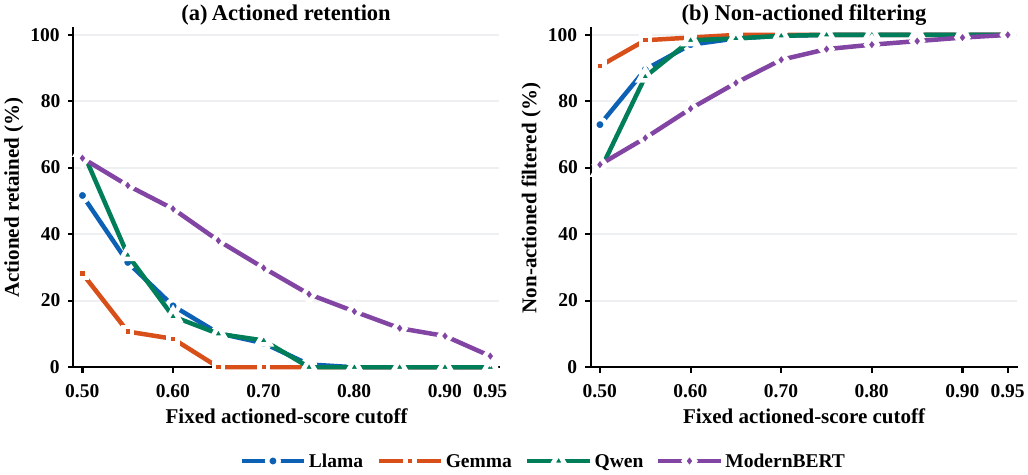}
    \caption{Fixed-score sensitivity on the time-wise test set using comment-only input. Higher cutoffs increase non-actioned filtering but reduce actioned retention.}
    \label{fig:rq3_fixed_score_sensitivity}
\end{figure}
\subsubsection{Fixed Cutoff Sensitivity}

Rather than using thresholds derived from validation actioned recall targets, Fig.~\ref{fig:rq3_fixed_score_sensitivity} shows the gateway's performance under varying score cutoffs for the time-wise comment-only setting across all four fine-tuned models.
The results show that raising the cutoff from 0.50 to 0.70 reduces the actioned retention from 65.10\% to 8.05\% ($\Delta 57.05$) for Qwen and from 51.68\% to 7.21\% ($\Delta 44.47$) for Llama, while both filter 99.73\% of the non-actioned comments at 0.70. At a cutoff of 0.90, Llama, Gemma, and Qwen do not retain any actioned comments, compared with 9.40\% for ModernBERT. These results suggest that the gateway's behavior is highly sensitive to the chosen cutoff threshold. 

\subsubsection{Exploratory Threshold Transfer to Atlassian}
We now apply the thresholds selected for at least 95\% actioned recall on OSS validation data to the Atlassian dataset.
Table~\ref{tab:rq3_atlassian_transfer} shows that Llama comment-only yields relatively similar actioned retention to that on OSS data.
Llama comment-only retains 95.54\% of the actioned comments while filtering 10.26\% of the non-actioned comments. Adding the code diff increases filtering to 31.20\%, but retention falls to 82.67\%.
Gemma comment-only retains 99.50\% of the actioned comments but filters only 0.64\% of the non-actioned comments, approaching the show-all baseline. Gemma comment-plus-diff filters 44.66\% of the non-actioned comments but retains only 59.90\% of the actioned comments, suppressing 81 of the 202 actioned cases. Consequently, its higher filtering rate comes at a substantial loss of the actioned comments.
These results suggest that gateway policies learned from open-source data can transfer to industrial settings, but their effectiveness varies considerably across models and input representations.

Compared with Llama comment-only, the zero-shot baselines filter more non-actioned comments (25.43\%--83.76\%) but retain fewer actioned comments (32.67\%--81.68\%). This comparison reflects a retention--filtering trade-off at different operating points.


\begin{table}[!t]
\centering
\caption{Gateway performance on Atlassian comments.}
\label{tab:rq3_atlassian_transfer}
\scriptsize
\parbox{\columnwidth}{%
\raggedright
Rates are percentages.
}
\par\vspace{2pt}
\setlength{\tabcolsep}{2pt}
\renewcommand{\arraystretch}{1.08}
\begin{tabular*}{\columnwidth}{@{\extracolsep{\fill}}llrr@{}}
\hline
Model & Input &
\shortstack{Actioned retained} &
\shortstack{Non-actioned filtered} \\
\hline
Show all &  & 100.00 & 0.00 \\
\hline
\multicolumn{4}{c}{\textit{Gateways with OSS-selected thresholds}} \\[2pt]
Llama (Q8\_0) & Comment & 95.54 & 10.26  \\
& + diff & 82.67 & 31.20 \\
Gemma & Comment & 99.50 & 0.64 \\
& + diff & 59.90 & 44.66 \\
\hline
\multicolumn{4}{c}{\textit{Zero-shot baselines (original binary predictions)}} \\[2pt]
Luna (Low) & Comment & 71.29 & 38.46\\
& + diff & 76.24 & 36.75\\
Luna (Medium) & Comment & 81.19 & 27.35 \\
& + diff & 79.70 & 30.56 \\
Luna (High) & Comment & 81.68 & 25.43 \\
& + diff & 80.69 & 35.26 \\
Haiku 5.5 (Low) & Comment & 47.03 & 70.30  \\
& + diff & 32.67 & 83.76 \\
Haiku 5.5 (Medium) & Comment & 60.89 & 59.19\\
& + diff & 49.50 & 71.58  \\
Haiku 5.5 (High) & Comment & 64.85 & 48.08  \\
& + diff & 51.98 & 67.95 \\
\hline
\end{tabular*}
\end{table}

\section{Discussion and Implications}
\textbf{OSS-trained gateways can transfer to industrial settings, but calibration is essential.} While OSS-fine-tuned models achieved comparable balanced accuracy to strong zero-shot baselines on the Atlassian dataset, their retention-filtering trade-offs varied substantially across models. Notably, Llama comment-only maintained a similar actioned retention in both OSS and industrial settings, suggesting that some signals of developer response generalize across contexts. However, other models showed markedly different operating characteristics, indicating that deployment thresholds learned from OSS data should be validated on organization-specific data before adoption.

\textbf{Adding the reviewed diff does not consistently improve cross-setting performance.} Across both prediction and gateway evaluations, adding the reviewed diff did not consistently improve performance and may reduce actioned retention. This finding suggests that review comments themselves capture much of the information needed to predict developer response, whereas diff information may introduce project-specific signals that do not transfer well across environments.

\textbf{Gateway policies should prioritize retention requirements rather than prediction accuracy alone.} Our sensitivity analysis shows that threshold selection has a large impact on gateway behavior. Aggressive thresholds can filter nearly all non-actioned comments but may also suppress many actioned comments. Therefore, practitioners should define acceptable retention targets based on the cost of missing actionable feedback and tune thresholds accordingly. For initial deployment, a high-retention policy (e.g., targeting around 95\% actioned retention) may offer a safer balance between reducing review noise and preserving useful review comments.

\section{Threats to Validity}
\textbf{Construct validity.} Final-state comparisons may miss actions that were later reverted or implemented in separate PRs. Semantic linkage labels are generated by an LLM and validated on limited samples (100 GitHub comments and 30 Atlassian comments), hence labeling errors may propagate to the prediction and gateway analyses. Using Luna-generated labels as reference data may also favor Luna-based zero-shot predictions, although we additionally evaluate Haiku as an independent model.

\textbf{Internal validity.} LLM-based semantic judgments remain sensitive to prompts, model versions, and reasoning settings. Furthermore, OSS threshold-transfer results may be affected by changes in the underlying model configuration.

\textbf{External validity.} Our GitHub dataset covers only reconstructable top-level inline comments from merged PRs generated by four agentic reviewers. The Atlassian dataset is drawn from a single organization with different PR practices, limiting direct comparison with OSS results. The results may not generalize to other repositories, organizations, review tools, or future development practices. 

\section{Conclusion}
This paper examined the extent to which agentic code review comments result in actions and whether such actions can be predicted to support quality gateways. Using a large language model (LLM)-based semantic linkage method, we found that 32.8\%--52.2\% of agentic review comments with definitive labels were actioned, with many responses extending beyond the reviewed code location. We further showed that comment actionability can be predicted with moderate accuracy using review-time information. Fine-tuned models achieved performance comparable to strong zero-shot LLMs while generally producing fewer false alarms, and review comments alone often provided sufficient predictive signal. We also evaluated prediction-based quality gateways that prioritize comments likely to be actioned. On random OSS test splits, the best gateway averaged 95.2\% actioned retention and 22.3\% non-actioned filtering under the 95\% validation-recall policy. Furthermore, models trained on open-source data demonstrated partial transferability to an industrial setting, although gateway effectiveness depended on the model and input representation. These findings demonstrate the feasibility of using actionability prediction to support filtering of agentic review comments. Future work can investigate organization-specific adaptation strategies and assess the impact of quality gateways on developer productivity, review efficiency, and trust in agentic review tools.




\section{Data Availability}
The replication package for the GitHub experiments is publicly available on Zenodo~\cite{replication_package}. The Atlassian dataset cannot be publicly released due to confidentiality restrictions.

\end{document}